\documentclass[aps,pra,twocolumn,superscriptaddress,nofootinbib]{revtex4-2}
\usepackage{float}
\usepackage{physics}
\usepackage{amsmath,amssymb,graphicx,bm}
\usepackage{subfig}
\usepackage{comment}
\usepackage{placeins}
\usepackage[colorlinks=true,citecolor=blue,linkcolor=blue,urlcolor=blue]{hyperref}
\newcommand{\Eprint}[2]{}   
\usepackage{ragged2e}
\makeatletter
\long\def\@makecaption#1#2{%
  \par
  \vskip\abovecaptionskip
  \small
  \noindent\justifying\textbf{#1}~#2\par
  \vskip\belowcaptionskip
}
\makeatother
\newcommand{\subfig}[2]{%
    {\textsf{\textbf{#1}}} 
    \vtop{
    \kern -2pt
    \hbox{\hskip -4pt #2}
}}
\begin{document}
\title{Steady-state Phases in Driven-Dissipative Spin Ensembles}

\author{Alakesh Baishya}
\email{alakesh.baishya@tu-berlin.de}
\affiliation{Institute of Physics and Astronomy, Technische Universität Berlin, Hardenbergstr.~36 EW 7-1, 10623 Berlin, Germany}

\author{Javad Kazemi}
\affiliation{Parity Quantum Computing Germany GmbH, Schauenburgerstraße 6, 20095 Hamburg, Germany}

\author{Hendrik Weimer}
\affiliation{Institute of Physics and Astronomy, Technische Universität Berlin, Hardenbergstr.~36 EW 7-1, 10623 Berlin, Germany}

\date{\today}

\begin{abstract}
  We investigate the non-equilibrium steady-state phase diagram of a driven-dissipative nitrogen-vacancy center in diamond coupled to a nuclear spin bath. We employ a variational approach and analyze the steady-state phase transition of the collective nuclear spin environment. We consider both regular and disordered distributions of the nuclear spins, finding in both cases a similar first-order transition between different nuclear spin polarizations. To this end, we develop a functional form for the variational parameters, which allows us to greatly reduce the number of optimization parameters in the disordered case. Our results demonstrate that driven-dissipative polarization of nuclear spins is also possible in strongly disordered spin ensembles.
\end{abstract}

\maketitle

\section{Introduction}

Driven-dissipative quantum many-body systems have attracted
considerable attention, as they exhibit a rich interplay between
coherent dynamics, interactions, and various forms of dissipation
\cite{Kasprzak2006,Lai2007,Syassen2008,Verstraete2009,Baumann2010,Carusotto2013,Lemeshko2013a,Marcuzzi2016,Letscher2017,Helmrich2020,Weimer2021,sieberer2025universality}. In
contrast to closed quantum systems evolving unitarily, driven open
systems are continuously subjected to external fields while
simultaneously interacting with an environment. This competition
between coherent driving, many-body correlations, and irreversible
processes can generate non-equilibrium steady states with no
equilibrium analogues \cite{Diehl2008,Kraus2008,Minganti2018}. Such physics appears naturally in many
experimental platforms where coherent control is dominant but residual
noise is unavoidable, including solid-state spin defects like the
nitrogen-vacancy (NV) center in diamond \cite{Doherty2013,Schirhagl2014}. Of special interest is a
situation where a single NV center undergoes driving and dissipation,
while being coherently coupled to a surrounding nuclear spin ensemble
\cite{Kessler2012,Childress2006,Hanson2008}. Here, we show that the steady-state phase diagram
remains qualitatively intact when subjecting the system to disorder by
random positioning of the nuclear spins.

Simulating driven–dissipative many-body systems, however, remains a
major challenge \cite{Weimer2011}.\ The Hilbert-space dimension of an
$N$-body quantum system grows exponentially as $2^N$, and in the
open-system setting the density matrix scales even more severely as
$4^N$. The Lindblad master equation, which governs the Markovian
evolution of such systems, couples coherent Hamiltonian terms to
incoherent jump processes, making exact integration feasible only for
small system sizes. While numerical solvers allow accurate simulations
of small systems, and trajectory-based methods like quantum Monte
Carlo wave functions can extend this limit slightly, both approaches
become computationally prohibitive for larger many-body systems. For larger system sizes, variational methods \cite{Weimer2015,Weimer2015a,Cui2015,Mascarenhas2015, Overbeck2016,Overbeck2017,Nagy2018,Hartmann2019,vicentini2019variational,Pistorius2020,Pistorius2020a,kazemi2023driven} have been found to be particularly useful. In many cases, they allow to obtain qualitatively correct results using only a small number of variational parameters.

\begin{figure}[t]
  \centering
  \includegraphics[width=\linewidth]{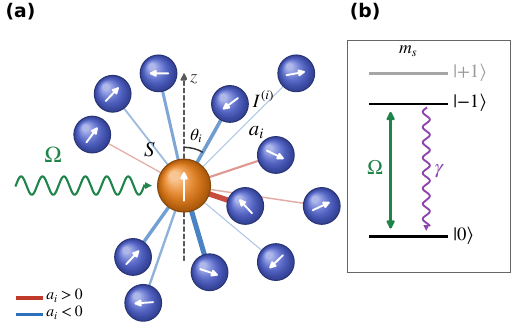}
  \caption{(a)~Schematic of the NV electron spin $S$ coupled to randomly placed ${}^{13}\mathrm{C}$ nuclear spins $I^{(i)}$ via hyperfine couplings $a_i$. The line width is proportional to $|a_i|$, the color indicates the sign of $a_i$, and $\theta_i$ is the angle between the NV axis $z$ and the vector connecting $S$ to $I^{(i)}$. (b)~Electronic level scheme: the drive $\Omega$ couples $\ket{0}$ and $\ket{-1}$, and $\ket{-1}$ decays to $\ket{0}$ at rate $\gamma$.}
  \label{fig:nv center}
\end{figure}

The NV center in diamond has important quantum technological
applications in the quantum sensing of magnetic fields
\cite{Kuckso2013,Rondin2014,Raghunandan2018}. The performance of
NV-based quantum sensors strongly depends on the local environment \cite{Balasubramanian2009,BarGill2013},
making the control of the degrees of freedom in the surroundings of
NVs particularly interesting. At the same time, NV centers offer a
highly controllable platform to investigate driven-dissipative
dynamics \cite{Robledo2011}. These has led to ideas to use the
driven-dissipative dynamics of NV centers to spin polarize the nuclear
spin bath surrounding it \cite{Kessler2012}, reducing a significant
source of imperfections for quantum sensing.

In this work, we study driven-dissipative steady-state phase
transitions in the collective nuclear-spin environment surrounding the
NV center in diamond using the variational principle for open systems
\cite{Weimer2015}. The variational approach reformulates the Lindblad
master equation into a computationally tractable norm, expressed in
terms of a variational density matrix. By optimizing the variational
parameters of density matrix, the method approximates the steady state
of the system, enabling the exploration of dissipative phase
transitions in the nuclear spin environment beyond the reach of exact
numerical simulations. We put particular emphasis on the role of
disordered couplings between the NV and the nuclear spins. This produces some challenges for the implementation of the variational solution, as the number of variational parameters diverges with the number of nuclear spins. We avoid this divergence by replacing the variational parameters by few simple parametrized functions, which we benchmark against the full variational solution for small systems. This allows us to demonstrate that nuclear spin bath polarization is possible even in disordered spin ensembles.

\section{Theoretical Framework}
We model the NV center and its surrounding nuclear-spin environment using a central-spin Hamiltonian within a Lindblad open-system framework, which captures both coherent control of the electron spin and dissipative processes arising from its coupling to the environment \cite{Kessler2012, Christ2007}.
The time evolution of the density matrix $\rho$ is governed by the Lindblad master equation
\begin{equation}
\frac{d\rho}{dt}
= -i[H_S + H_I + H_{SI},\,\rho]
+ \sum_j \left( c_j \rho c_j^\dagger
- \tfrac12 \{ c_j^\dagger c_j, \rho \} \right),
\label{eq:LME_combined}
\end{equation}
where the operators $c_j$ describe dissipation channels such as
dephasing or spin relaxation.\ Within this work, we consider a single
dissipation channel by introducing spontaneous decay $c=
\sqrt{J\gamma}\sigma_{-}$ acting on the electron spin, where $J=N/2$
is the total angular momentum of $N$ spin $1/2$ nuclear spins.

The coherent dynamics follow from a Hamiltonian inspired by the NV-center central-spin model:
\begin{align}
\begin{split}\label{eq:H_combined}
H_S &= J\Omega (S_{+} + S_{-}),\\[3pt]
H_I &= \sum_{i=1}^N \delta\omega\, I_{z}^{(i)},\\[3pt]
H_{SI} &= \sum_{i=1}^{N} \frac{a_i}{2}\left( S_{+}I_{-}^{(i)} + S_{-}I_{+}^{(i)} \right)
+ a_i\, S_{+}S_{-} I_{z}^{(i)} .
\end{split}
\end{align}
Here $S_{\alpha}$ and $I_{\alpha}^{(i)}$ ($\alpha = +,-,z$) denote the electron and nuclear spin operators, see Fig.~\ref{fig:nv center}.  
The term $J\Omega$ sets the strength of the external driving of the electron spin, and this Rabi frequency $\Omega$ serves as one of the main control parameters whose critical value we determine in this work.  
The second key parameter is the effective hyperfine detuning $\delta\omega = \omega - a/2$, defined via the bare detuning $\omega$ and hyperfine coupling strength $a$.

To incorporate spatial inhomogeneity in the nuclear environment, the hyperfine coupling strengths $a_i$ are obtained from the magnetic dipole–dipole interaction \cite{Gali2008,Maze2008}
\begin{equation}
a_i =
\frac{\mu^{2}}{4|\mathbf r_i - \mathbf r_e|^{3}}
\left(1 - 3\cos^{2}\theta_i\right),
\label{eq:dipole-dipole}
\end{equation}
where $\mu$ is the magnetic dipole moment, $\theta_i$ is the angle between the NV axis (taken along $z$) and the vector connecting the electron spin at $\mathbf r_e$ to the $i$-th nuclear spin at $\mathbf r_i$.
This combined Hamiltonian–Lindblad formulation provides the complete theoretical description used to identify the critical values of $\Omega$ and $\omega$ governing the non-equilibrium phase transition.

Disordered hyperfine couplings are particularly important for realistic NV-center environments, where the electronic spin interacts with many ${}^{13}\mathrm{C}$ nuclear spins at varying distances and orientations \cite{Smeltzer2011,Abobeih2019}. Such inhomogeneity is unavoidable in experiments \cite{Childress2006} and must be accounted for when modeling driven–dissipative dynamics in solid-state spin systems.

\section{Variational Treatment of the NV Center}

The variational principle for open quantum systems extends the conventional energy minimization of closed systems to the context of dissipative dynamics by minimizing a norm derived from the time derivative of the Lindblad master equation. This method provides an efficient way to approximate the non-equilibrium steady state described by the quantum master equation for Markovian dynamics, as in Eq.~\eqref{eq:LME_combined}, where the steady state satisfies $\frac{d\rho}{dt} = 0$.\ While mean-field approximations simplify the problem by neglecting site-to-site correlations and reducing it to an effective one-body description, they tend to overestimate collective phenomena, such as bistability, in steady-state phase transitions \cite{Weimer2015}.\ To overcome this limitation, the steady state is approximated using a variational density matrix.\ Here, we employ product states of the form $\rho_{\text{var}} = \bigotimes_i \rho_i$, where $\rho_i$ is the reduced density matrix of site $i$, and minimize the norm $\|\dot{\rho}\| = \|-i[H,\rho] + D(\rho)\|$ to approximate the steady state. The variational norm is always non-negative, $\|\dot{\rho}\| \geq 0$.

\begin{figure}[!htbp]
\centering
\begin{tabular}{c}
  \subfig{(a)}{
\includegraphics[width=0.45\textwidth]{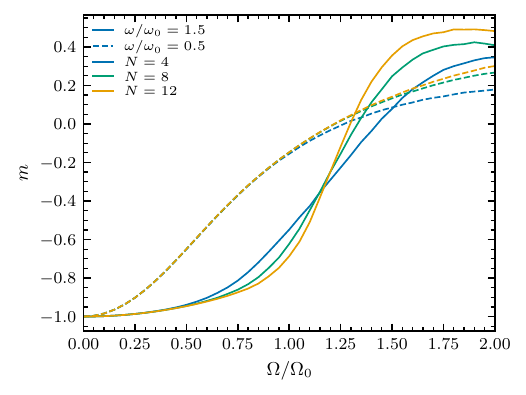}
  } \\
  \subfig{(b)}{
\includegraphics[width=0.45\textwidth]{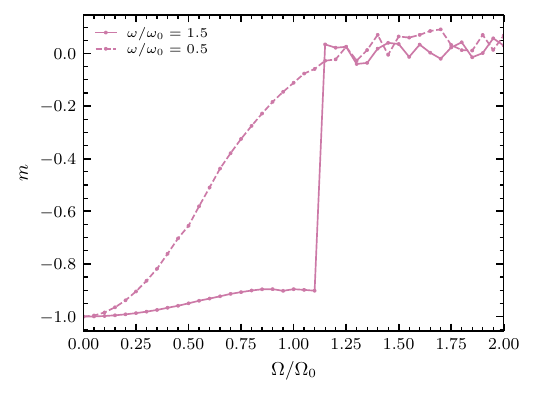}
  }
\end{tabular}
\caption{Magnetization $m$ as a function of $\Omega/\Omega_0$ for 
$\omega/\omega_0 = 1.5$ (solid) and $\omega/\omega_0 = 0.5$ (dashed). 
(a)~Monte Carlo results for $N = 4, 8, 12$. 
(b)~Variational results for $N = 100$.}
\label{fig:mc_var_comparision}
\end{figure}

For the variational ansatz, we adopt a Gutzwiller product state for spin-$\frac{1}{2}$ systems,
\begin{equation}\label{Eq:rho_var_with_variational_par}
\rho_{\text{var}} = \bigotimes_{i=1}^{N} \frac{1}{2}\Big(I + \alpha_x^{(i)}\sigma_x + \alpha_y^{(i)}\sigma_y + \alpha_z^{(i)}\sigma_z\Big),
\end{equation}
where the coefficients $\alpha_{x,y,z}^{(i)}$ are variational parameters constrained by $(\alpha_x^{(i)})^2 + (\alpha_y^{(i)})^2 + (\alpha_z^{(i)})^2 \leq 1$ to ensure positivity of the density matrix. The goal is to obtain the best approximation to the true steady state by minimizing a cost function defined via the Hilbert–Schmidt norm
\[
F_v(\boldsymbol{\alpha}) = \frac{\|\mathcal{L}(\rho_{\text{var}})\|_2^2}{\|\rho_{\text{var}}\|_2^2} = \frac{\text{Tr}\big[\mathcal{L}^\dagger(\rho_{\text{var}})\mathcal{L}(\rho_{\text{var}})\big]}{\text{Tr}[\rho_{\text{var}}^2]},
\]
where $\mathcal{L}\equiv \dot{\rho}$ represents the Liouvillian. 

For the homogeneous case, we assume translational invariance and the variational ansatz takes the product form  $\rho_{\text{var}} = \bigotimes_i \rho_i$, with all site states being identical, i.e., $\rho_{i} = \rho_{1}$. Here, $\rho_{1}$ is parametrized by three variational parameters like Eq.~\eqref{Eq:rho_var_with_variational_par} and 
correspond to $x$,$y$ and $z$ components. This makes the homogeneous case simpler, as we have only three variational parameters regardless of the system size N. However, this is not true in the disordered case, as we cannot consider the same identical state for each site, i.e., $\rho_{var} = \rho_{1} \otimes \rho_{2}\otimes ....\otimes \rho_{N}$. This requires $3N$ variational parameters (3 per site), which makes minimization of the variational norm challenging.


\begin{figure}
    \centering
    \includegraphics[width=1\linewidth]{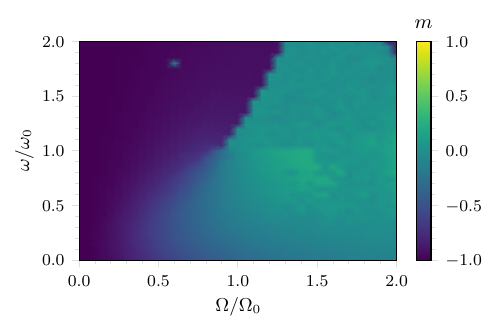}

\caption{Magnetization as a function of $\Omega/\Omega_{0}$ and $\omega/\omega_{0}$ demonstrating the steady-state properties for system size $N =100$ in the homogeneous case.}
\label{fig:var_comparison}
\end{figure}
\section{Results}
\subsection{Homogeneous case}

In this section, we first analyze the results for the homogeneous case with a constant hyperfine coupling strength $a$ to establish the collective behavior of the nuclear spin ensemble. We set the hyperfine coupling identical to the dissipation and use units where $\gamma = a = 1$. Figure~\ref{fig:mc_var_comparision}(a) shows the magnetization $m$ obtained from wave-function Monte Carlo simulations using the QuTiP library \cite{LAMBERT2026} for system sizes $N=4$, $8$, and $12$, while the variational result for $N=100$ is shown in Fig.~\ref{fig:mc_var_comparision}(b). The color map plot Fig.~\ref{fig:var_comparison} shows nuclear spin magnetization along z-direction $m= \frac{\langle I_z \rangle}{J}$ for different coordinates of $(\frac{\Omega}{\Omega_{0}},\frac{\omega}{\omega_{0}})$. From Fig.~\ref{fig:mc_var_comparision}(a), we noticed that with increasing system sizes, the $m$ values change. As we mentioned above, extending the Monte Carlo simulation to larger systems is not feasible due to high computational cost; We have analyzed the same homogeneous system using a variational approach.\ The variational approach effectively overcomes the computational constraints encountered in Monte Carlo simulations, whose computational cost grows rapidly with system size.\ We minimized the variational norm using the SLSQP optimization algorithm implemented in Python’s SciPy library, which yields the steady state. We perform both forward and backward sweeps, and a clear hysteresis loop is observed, indicating the presence of a first-order phase transition.\ The steady state we consider corresponds to the lower variational norm obtained from the forward and backward sweeps at each ($\frac{\Omega}{\Omega_{0}}$,$\frac{\omega}{\omega_{0}}$). Additionally, we see in Fig.~\ref{fig:mc_var_comparision}(b), a sharp boundary line starting from coordinate $(\Omega/\Omega_0,\, \omega/\omega_0) \approx (1,\,1)$ indicating first order phase transition. Thus, the variational approach captures the essential physics of the phase transition, and it provides a practical framework for exploring regimes that are inaccessible to Monte Carlo methods.

Notably, the bistable region reported in Ref.~\cite{Kessler2012} does not appear in our analysis, indicating the absence of steady-state bistability within the variational framework. Our results instead suggest a unique steady state across the parameter regimes studied.\ This finding is consistent with previous work, such as Ref.~\cite{Kazemi2021b}, which demonstrated that mean-field bistability is an artifact of neglecting correlations and vanishes in the thermodynamic limit. In that limit, the apparent bistable behavior is replaced by a sharp first-order transition in the system's magnetization, rather than the coexistence of multiple steady states.

\begin{figure}[bp]
    \centering
    \includegraphics[width=0.9\columnwidth]{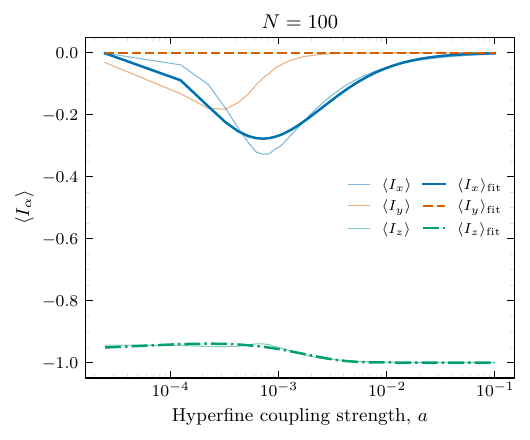}
    \caption{Expectation values $\langle I_\alpha \rangle$ 
    ($\alpha = x, y, z$) as a function of the hyperfine 
    coupling strength $a$, along with the corresponding 
    fitting functions, for the homogeneous case with $N = 100$.}
    \label{fig:fit_functional}
\end{figure}

\subsection{Disordered case}

\begin{figure}[!htbp]
\centering
\begin{tabular}{c}
  \subfig{(a)}{
\includegraphics[width=0.45\textwidth]{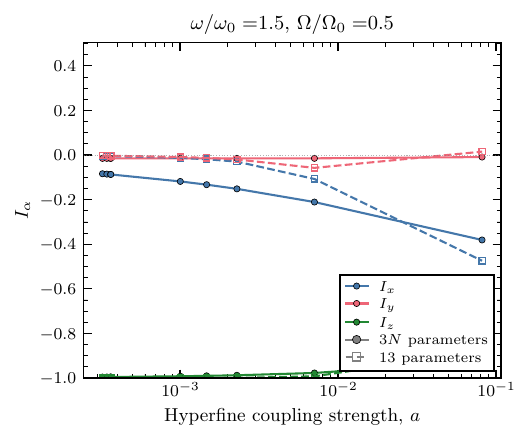}
  } \\
  \subfig{(b)}{
\includegraphics[width=0.45\textwidth]{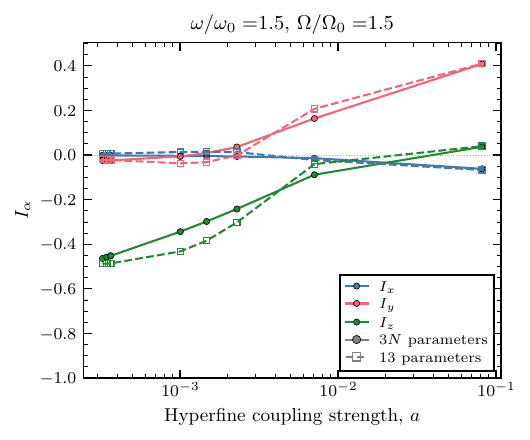}
  }
\end{tabular}
\caption{Comparison of $I_\alpha$ ($\alpha = x, y, z$) as a function of the hyperfine coupling strength $a$ for $N = 10$ spins, based on $3N$ variational parameters. Results are presented for variational ansatz functions in the regimes (a) before and (b) after the transition region.}
\label{fig:comparison_plots}
\end{figure}

\begin{figure}
    \centering
    \includegraphics[width=7.5cm]{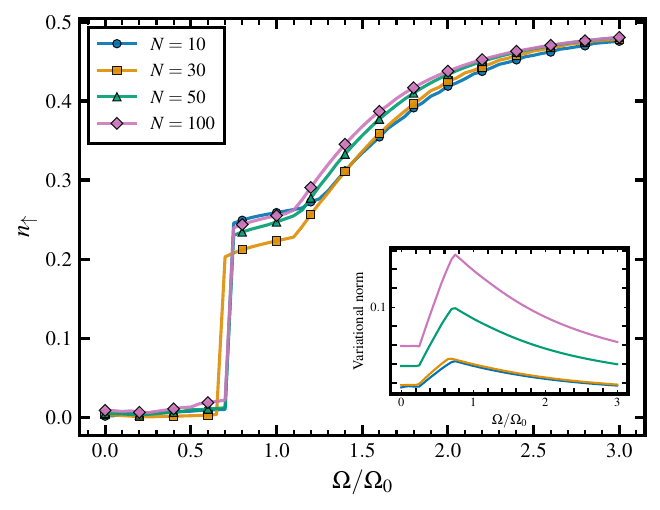}
    \caption{
      Spin-up density $n_\uparrow$ for the disordered case, where hyperfine coupling strengths $a_{i}$ are generated using the dipole-dipole interaction. The inset shows the minimum variational norm corresponding to each $n_\uparrow$ value as a function of $\Omega/\Omega_{0}$.}
    \label{fig:inhomo_variational}
\end{figure}

We now discuss the disordered case, where we consider different
hyperfine coupling strengths $a_i$, denotes the hyperfine coupling
strength between the NV electronic spin and the $i$th nuclear
spin.\ The different $a_i$ values are determined by the dipole–dipole
interaction as given by Eq.~\eqref{eq:dipole-dipole}, obtained by
placing the NV center and the nuclear spins in a box of unit volume
according to a uniform distribution. Unlike in the homogeneous case,
optimizing the variational norm is challenging in the disordered
case. In the homogeneous case, we have only $6$ variational parameters
irrespective of the system size N, but this is not the case for an
disordered configuration. In the disordered case, direct
implementation of the variational principle requires $3N$ variational
parameters, since different coupling strengths are used between the
electron and individual nuclear spins. Optimizing a large number of
variational parameters becomes computationally challenging at large
$N$, with a high chance of getting stuck in local minima during the
minimization of the variational norm.\ To mitigate this issue, we
observe the behavior of the $I_x$, $I_y$, and $I_z$ nuclear spin
components as a function of the hyperfine coupling $a$ for homogeneous
case along line $\omega/\omega_{0} = 1.5$,
Fig.~\ref{fig:fit_functional} for total $100$ spins and then we used
the three variational functions,
\begin{equation}\label{fitting_funtions}
\begin{aligned}
I_{x} &= b_{I_x}^{(1)} \, \lvert a_i \rvert^{\, b_{I_x}^{(0)} - 1}
        \exp\!\left(- \lvert a_i \rvert^{\, b_{I_x}^{(2)}}\right)
        + b_{I_x}^{(1)} \exp\!\left(- \lvert a_i \rvert\right)
        - b_{I_x}^{(1)}, \\
I_y &= -\frac{b_{I_y}^{(0)}}{|a_i| b_{I_y}^{(1)}}
        \exp\!\left[-\frac{b_{I_y}^{(2)}}{b_{I_y}^{(1)}}
        (\ln|a_i|-b_{I_y}^{(2)})^2\right]-b_{I_y}^{(3)},\\
I_z &=  \lvert a_{i} \rvert^{b_{Iz}^{(0)}-1)}(1 - \lvert a_{i} \rvert)^{\frac{(b_{Iz}^{(1)}-1}{b_{Iz}^{(2)}}} - 1.     
\end{aligned}
\end{equation}
as a functional ansatz for the disordered
case. Fig.~\ref{fig:comparison_plots} compares the behavior of $I_x$,
$I_y$, and $I_z$ components for the nuclear spins, considering the
variational functional and $3N$ variational parameters to the
ansatz. We check the results before and after the transition region. In
both cases, the behavior of $I_x$,$I_y$, and $I_z$ of nuclear spin
components agrees. Hence, using a variational functional ansatz
captures the correct behavior, and ultimately results in a constant
number of variational parameters independent of the system size.
Including the electronic spin of the NV center and the fitting
function corresponding to the nuclear spins, we use in total $13$
variational parameters: 3 for the electronic spin of the NV center,
$\alpha_x$, $\alpha_y$, $\alpha_z$ and $10$ for the nuclear spin
components, the parameters $b_{I_\alpha}^{(k_\alpha)}$ are introduced,
where $\alpha \in \{x,y,z\}$, $k_x = 0,1,2$, $k_y = 0,1,2,3$, and $k_z
= 0,1,2$ (see
Eq.~\eqref{fitting_funtions}). Fig.~$\ref{fig:inhomo_variational}$ shows
the spin-up density for $N=10$, $30$, $50$ and $100$ in the presence
of disorder for a single line of $\omega/\omega_0$. Specifically, we
observe a steep jump around $\Omega/\Omega_{0} \approx 0.7$ occurs,
which signals a first-order phase transition. These results underline that the qualitative features of the phase diagram are still present even for disordered systems and polarization of the nuclear spin bath remains possible.

\section{Conclusion}
In summary, we have analyzed the steady-state phase transition of the
driven-dissipative NV center coupled to a nuclear spin ensemble. Using
a variational approach, which is in good agreement with wave-function
Monte Carlo simulations, we find a first-order transition in the
magnetization of the nuclear spin bath. This transition is present
both for homogeneous and disordered nuclear spin configurations. Our
work paves the way for future theoretical and experimental
investigations of the driven-dissipative dynamics of NV centers
interacting with a nuclear spin bath.

\begin{acknowledgments}
  We acknowledge fruitful discussions with N.~Bar-Gill.  This work was
  funded by the Volkswagen Foundation.
\end{acknowledgments}
\bibliographystyle{apsrev4-2}
\bibliography{bib}
\end{document}